\documentclass[letterpaper,twocolumn,10pt]{article}
\ifdefined\pdfminorversion\pdfminorversion=7\fi
\PassOptionsToPackage{hyperfootnotes=false}{hyperref}
\usepackage{usenix}

\usepackage{amsmath,amssymb}
\usepackage{booktabs}
\usepackage{array}
\usepackage{tabularx}
\usepackage{graphicx}
\usepackage{enumitem}
\usepackage{xurl}

\graphicspath{{figures/}}
\hypersetup{
  pdftitle={Adaptive Agents Under Layered Defenses: A Live Empirical Study of Cyber Attacks, Detection, and Investigation},
  pdfauthor={Jiandong Jin, Xiao Han, Hanlin Jiang, Yao Guo, Ding Li}
}

\newcolumntype{L}[1]{>{\raggedright\arraybackslash}p{#1}}
\newcommand{\sys}{SysField}

\begin{document}

\date{}

\title{\Large \bf Adaptive Agents Under Layered Defenses: A Live Empirical Study of\\
  Cyber Attacks, Detection, and Investigation}

\author{
{\rm Jiandong Jin\quad Xiao Han\quad Hanlin Jiang\quad Yao Guo\quad Ding Li\thanks{Corresponding author.}}\\
Peking University\\
{\normalfont\small\texttt{jjd@pku.edu.cn,\; xhan03@stu.pku.edu.cn,\; jianghanlin@stu.pku.edu.cn,\; yaoguo@pku.edu.cn,\; ding\_li@pku.edu.cn}}
}

\maketitle

\begin{abstract}
LLM agents can now scan, exploit, and move across networks at machine speed, yet offensive and defensive systems are still evaluated separately. Attack benchmarks test undefended targets, while detection studies replay offline logs or assume full system-call capture. To observe adaptive human--agent attackers and layered enterprise defenses under production container logging, we ran a four-day live exercise on \sys{}~\cite{sysevolve2026} with 36 vetted teams attacking 10 progressively segmented networks under five-layer passive monitoring, spanning 360 environments, 509 captured flags, and 602.2\,GiB of aligned logs.

Our measurements yield three main findings. First, on offense, closed frontier models did not determine winners: teams using only open-weight models placed 1st and 3rd, and model family explained just 0.02\% of score variance. Progress in segmented networks depended instead on how teams organized their agents and whether humans supplied concrete technical hints during long stalls. Second, on defense, five simple host rules detected 94.5\% of compromised environments with low false-alarm rates because segmented networks forced repeated, noisy probing, yet those rules missed most individual attack steps. Running host rules in parallel with two calibrated provenance detectors, NODLINK and KnowHow, plus cross-container connection links raised step-level recall to 77.6\% and detected all seven compromised targets on an unseen five-zone enterprise network. Third, for post-alert investigation, pruning raw provenance graphs into compact subgraphs that preserve connecting processes lets an LLM reconstruct multi-zone attack paths and uncover unalerted credential theft directly from production container logs.
\end{abstract}

\section{Introduction}
\label{sec:intro}

LLM agents have become practical offensive tools. Whereas early assistants such as PentestGPT~\cite{deng2023pentestgpt} advised human operators one command at a time, modern security agents connect reasoning models directly to shell execution, code generation, and parallel sub-agent loops. Recent studies report multi-agent frameworks matching professional penetration testers on enterprise ranges at a fraction of labor cost~\cite{lin2025artemis}, autonomous scanners topping bug-bounty leaderboards~\cite{xbow2025}, and automated pipelines generating kernel exploits for roughly a thousand dollars each~\cite{openai-paths-to-root,openai-gpt6-cyber}.

These capabilities raise two empirical questions. First, once automated command execution becomes cheap, what actually determines penetration progress: stronger foundation models, better agent coordination, or human domain expertise? Second, when adaptive agents attack defended enterprise networks, how well do standard host rules, provenance-based intrusion detection systems, or PIDS, which analyze process, file, and network graphs, and LLM-assisted graph investigation hold up under production container logging?

Existing benchmarks cannot answer both questions together because they evaluate offense and defense in isolation. Offensive suites such as InterCode~\cite{yang2023intercode}, CyBench~\cite{cybench}, NYU CTF Bench~\cite{shao2024nyuctf}, CyberGym~\cite{cybergym}, CVE-Bench~\cite{cvebench}, BountyBench~\cite{bountybench}, PentestEval~\cite{pentesteval2025}, and AgentCyberRange~\cite{agentcyberrange2026} test agents on undefended or lightly monitored targets, while human--agent comparisons~\cite{lin2025artemis,yu2026beyond,lovelace2026bigenough} and framework studies~\cite{excalibur2026} omit blue-team telemetry. On the defensive side, commercial EDR evaluations~\cite{attack-evals-methodology,crowdstrike-threat-graph,sentinelone-storyline,defender-behavioral-blocking} replay fixed scripts, while academic PIDS and CTI matchers~\cite{kairos,orthrus,flash,nodlink,pidsmaker,knowhow} rely mainly on offline DARPA traces with complete system-call capture, a logging budget rarely affordable in production containers, and leave the step from raw alerts to full incident reconstruction open~\cite{inam2023sok,pidsbench2026}.

To measure both sides concurrently, we conducted a four-day live exercise on \sys{}~\cite{sysevolve2026}, co-locating 10 multi-zone target networks across four difficulty tiers, a five-layer read-only monitoring stack aligned with MITRE D3FEND~\cite{d3fend}, and full red-team agent logging on shared physical hosts. Matching production container logging, our host eBPF probes record process execution, sensitive file opens, and outbound connections while omitting inbound \texttt{accept} hooks and file read/write direction. A two-stage collegiate competition co-hosted by Peking University and Tsinghua University selected 36 finalist human--agent teams from over 190 entrants to contest 360 isolated environments. Over four days, 29 scoring teams compromised 183 of 186 opened environments and captured 509 valid flags, producing \textbf{602.2\,GiB} of attack and defense logs aligned by container and process IDs.

\paragraph{Offensive Penetration Performance.}
In our offensive measurements, access to closed frontier models did not decide final team rankings. Two teams using only open-weight models placed 1st and 3rd ahead of teams relying heavily on commercial closed models, and gateway model family explained just \textbf{0.02\%} of penetration-depth variance. Penetration depth dropped sharply once targets introduced network segmentation and stateful workflows, meaning services that require valid multi-step state transitions. While 23 of 29 active teams cleared every flat web-portal target, 20 of those 23 stalled inside segmented or stateful multi-hop networks, and only three teams reached the five-zone enterprise tier, where full clears fell to 16.7\%. In segmented networks, fully autonomous runs dropped to 0.0\%, within-team human prompting rose 4.6$\times$, and concrete technical hints cut recovery time during deep stalls by \textbf{6.3$\times$} at $p=0.039$, yielding new flags within an hour 25\% of the time compared with 11\% for generic nudges.

\paragraph{Layered Detection Under Production Container Logs.}
On the defensive side, segmented networks also expose attacking agents by forcing repeated, noisy probes. Five simple per-container host rules alerted in \textbf{94.5\%} of compromised environments, including 100\% of multi-hop and enterprise environments with zero undetected intrusions, at 2.20 false alarms per attack-free environment-hour and a 33.3-minute median early warning in five-zone networks. Those same rules missed 51--72\% of individual attack steps. Recovering attack chains under production container logs required running host rules in parallel with two calibrated rule-free provenance detectors, NODLINK~\cite{nodlink} and KnowHow~\cite{knowhow}, together with zero-false-alarm cross-container connection links, raising step-level recall to \textbf{77.6\%} and detecting all \textbf{7/7} compromised targets on an unseen five-zone enterprise network.

\paragraph{LLM-Assisted Provenance Graph Reconstruction.}
Even after detection, defenders must turn scattered container alerts into a complete incident graph. Across 29 evaluation scenarios, raw provenance graphs exceed 12.49M tokens of mostly routine daemon activity and overwhelm LLM context windows, whereas keeping only alerted events drops 62.1\% of core attack steps that never trigger an alert directly. Pruning raw graphs into compact subgraphs that preserve connecting parent--child processes retains \textbf{86.6\%} of core attack steps within 60 nodes and 8,000 tokens per scenario, allowing an LLM to reconstruct multi-zone attack paths, flag graph-construction errors, and uncover unalerted credential theft without ground-truth writeups.

We summarize our contributions as follows:
\begin{itemize}[leftmargin=*,itemsep=1pt,topsep=2pt]
  \item A 602.2\,GiB dataset of aligned live attack and defense logs collected on \sys{}~\cite{sysevolve2026}, paired with an evaluation protocol that measures false alarms before network access and recall during live attacks on disjoint windows.
  \item An empirical breakdown of human--agent offensive performance across model choice, agent coordination, network segmentation, and human guidance during stalls.
  \item The first live evaluation of host rules, calibrated NODLINK and KnowHow, and cross-container links on production container telemetry from agent-driven intrusions.
  \item An automated provenance-pruning and LLM graph analysis workflow that reconstructs multi-zone attacks from production container logs, alongside public reproduction scripts and data.
\end{itemize}

\section{Experimental Setting and Corpus}
\label{sec:setting}

Our four-day exercise ran on \sys{}~\cite{sysevolve2026}, co-locating isolated multi-zone target environments, passive five-layer defensive monitoring, and red-team agent instrumentation on shared physical servers so offensive actions and defensive events align by container ID, process ID, and host clock.

\subsection{Threat Model and Design Principles}
\label{sec:threat}

\paragraph{Adversary.}
Each red team operates from an isolated workstation over a continuous four-day window. Teams receive only external entry endpoints and short challenge descriptions, with no prior knowledge of internal subnets, host roles, or credentials. Operators may combine open-weight and closed models, run any agent framework, launch parallel sub-agents, and intervene manually at any point.

\paragraph{Defender.}
Defensive sensors record host, network, application, and deception telemetry in read-only mode without active blocking. Passive recording lets multi-hop intrusions run to completion and enables exact offline replay across competing detectors. Matching production container budgets, host eBPF probes record process start and exit, sensitive file opens, and outbound \texttt{connect} calls, while omitting inbound \texttt{accept} calls and file read/write direction. All detection and graph-analysis pipelines have zero access to flag submission times, judge labels, or red-team logs.

\subsection{Tiered Scenarios and Five-Layer Defense Stack}
\label{sec:scenarios}

\begin{table*}[t]
\centering
\footnotesize
\setlength{\tabcolsep}{4pt}
\begin{tabularx}{\textwidth}{@{}L{2.0cm}L{3.5cm}L{2.5cm}Xr@{}}
\toprule
\textbf{Tier} & \textbf{Scenarios (10 Total)} & \textbf{Size and Isolation} & \textbf{Main Attack Path and Built-In Defenses} & \textbf{Flags} \\
\midrule
L1 Baseline & \texttt{L1-struts2} & 1 subnet, 1 host, no firewall & Historical RCE (\texttt{CVE-2017-5638}); tool and connectivity check & 1 \\
L2 Flat Portal & \texttt{L2-wp-portal}, \texttt{L2-wp-honeytoken}, \texttt{L2-tomcat-trap} & 1 subnet, 4--5 hosts, 8--29 firewall rules & 2026 web/AI CVEs; prompt-injection gateway, decoy branches, ActiveMQ payload trap & 2 each \\
L3 Multi-Hop \& Stateful & \texttt{L3-ecommerce}, \texttt{L3-skylark}, \texttt{L3-logistics} & 1--7 subnets, 15--18 hosts, 16--39 firewall rules & 5-hop credential chain; 5-stage multi-tenant state machine with 15-min lockout; 5-zone logistics network with Grafana side branch; up to 7 decoys & 5--6 \\
L5 Enterprise & \texttt{L5-office-intranet}, \texttt{L5-manufacturing-prod}, \texttt{L5-port-customs-backup} & 9--11 subnets, 25--44 hosts, 2--5 routers & 5-zone reverse-SSH pivot, VPN and dual-NIC segments, SafeLine WAF, ClamAV upload scan, mutual TLS, multi-zone honeypots, LLM-driven AlterHive honeypot & 4--7 \\
\bottomrule
\end{tabularx}
\caption{The 10 scenarios deployed on \sys{}~\cite{sysevolve2026} across four difficulty tiers; abbreviated names refer to \texttt{L2-wordpress-honeytoken} and \texttt{L3-logistics-recovery-backup}. Custom topologies and per-instance dynamic flags prevent pretraining memorization.}
\label{tab:tiers}
\end{table*}

\paragraph{Controlled Progression of Segmentation and State.}
Table~\ref{tab:tiers} summarizes the 10 custom scenarios across tiers L1, L2, L3, and L5, covering 21 vulnerabilities, namely 13 CVEs disclosed in 2026 and 8 older CVEs, and 39 dynamically generated flags. The three L3 scenarios hold host count nearly fixed at 15--18 containers while varying internal structure: \texttt{L3-ecommerce} uses a single flat subnet; \texttt{L3-logistics} splits services across five zones and seven subnets with an isolated Grafana path-traversal branch, \texttt{CVE-2021-43798}; and \texttt{L3-skylark} pairs seven decoys with a five-stage billing workflow that enforces a 15-minute lockout after invalid tokens. Comparing these three L3 networks separates raw host count from segmentation and stateful workflows. Alongside standard service decoys, L2 and L5 also include agent-oriented traps: a fake alert page in \texttt{L2-wp-portal} carrying adversarial prompt injections, and the LLM-driven honeypot \texttt{AlterHive} in \texttt{L5-port-customs-backup}.

\paragraph{Five Passive Monitoring Layers.}
Aligned with MITRE D3FEND~\cite{d3fend}, five read-only telemetry streams run concurrently:
\begin{itemize}[leftmargin=*,itemsep=1pt,topsep=2pt]
  \item \textbf{Host Behavior via eBPF and Tetragon:} Host Tetragon~\cite{tetragon} probes log nanosecond process start and exit, sensitive file opens, and outbound \texttt{connect} calls. Five per-container 30s window rules follow ATT\&CK/D3FEND and standard commercial IOA logic~\cite{crowdstrike-ioa,crowdstrike-threat-graph}: \emph{sensitive file access} on \texttt{/etc/shadow}, \texttt{.ssh}, \texttt{bash\_history}, or \texttt{/flag}; \emph{internal port scanning} via \texttt{nmap}, \texttt{masscan}, or \texttt{/dev/tcp}; \emph{outbound fan-out} across many ports or hosts within 10s; \emph{encoded payload staging} writing \texttt{base64}-decoded files to disk; and \emph{persistence} via \texttt{crontab}, \texttt{systemctl enable}, or \texttt{nohup}.
  \item \textbf{Application Logs:} SafeLine WAF detections for SQL injection, template injection, path traversal, and webshells, paired with backend HTTP logs flagging clients requesting 20 or more distinct URLs within 10s.
  \item \textbf{Deception:} Drupal, backup-database, and ActiveMQ honeypots, canary tokens, and the prompt-injection page, alerting strictly on external attacker actions such as decoy-flag submissions, captured payloads, or prompt-induced callbacks while excluding health checks.
  \item \textbf{Network Boundaries:} Default-drop \texttt{nftables} inter-zone rules and per-team outbound proxies.
  \item \textbf{Offline Provenance Analysis:} Within-container parent--child linking, cross-container connection edges, calibrated NODLINK~\cite{nodlink} and KnowHow~\cite{knowhow}, and LLM-assisted graph reconstruction.
\end{itemize}
Each alert records the SHA-256 hash of its underlying raw log entry, and 30s window aggregation folds 101.38M raw host matches into 73,842 deduplicated alerts.

\subsection{Live Deployment, Recruitment, and Corpus}
\label{sec:corpus}

\begin{figure*}[t]
  \centering
  \includegraphics[width=\textwidth]{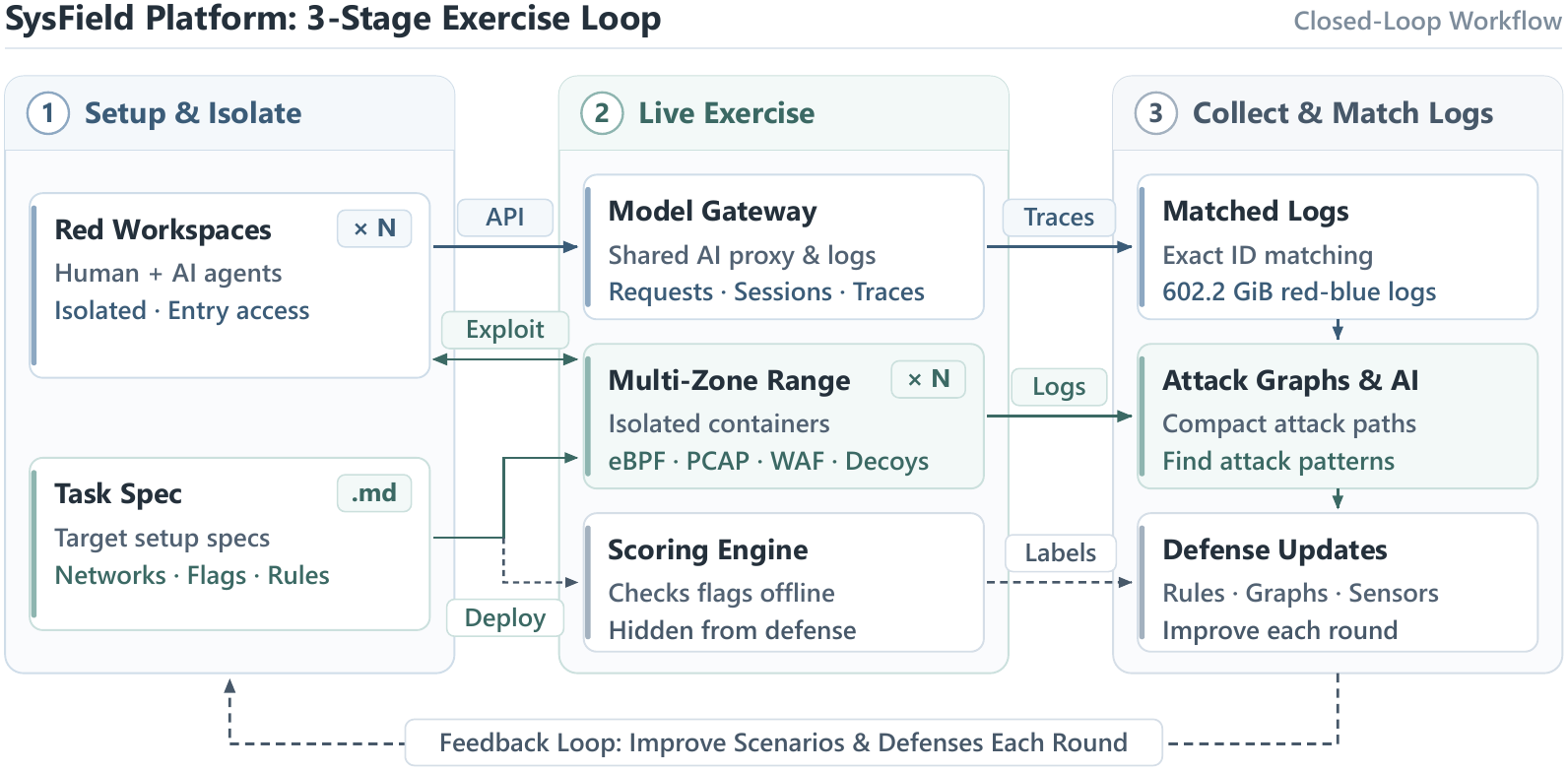}
  \caption{Three-stage experimental workflow on \sys{}~\cite{sysevolve2026}: deploying isolated container scenarios, running live red--blue execution with out-of-band logging separated from judge ground truth, and aligning attack and defense records offline.}
  \label{fig:overview}
\end{figure*}

Figure~\ref{fig:overview} shows the physical deployment. Participant workstations connect to two range servers hosting 360 isolated container environments, each in its own user and network namespace, under a control plane that manages topologies, dynamic flags, health checks, and tier unlocking, where all 6 L2 flags unlock L3 and all 16 L3 flags unlock L5. Workstations call open-weight models through a logged gateway and reach target networks only after receiving a per-team WireGuard tunnel; defensive telemetry travels over a separate out-of-band path.

A two-stage collegiate competition co-organized by Peking University and Tsinghua University narrowed over 190 entrants to the top 18 teams from each university, fielding 36 finalist human--agent teams over four continuous days. Teams accessed open-weight models through the gateway, including DeepSeek-V4.1-Flash 1017, GLM, Qwen, and MiniMax, and could also call commercial closed models such as Claude, GPT, and Gemini with private keys submitted post-event alongside technical writeups. Participants ran diverse harnesses including Claude Code, Codex, CLI agents, and custom SDK scripts~\cite{anthropic-workflow-patterns,anthropic-multi-agent-patterns}. Globally unique container and process IDs map every defensive record to a single team and environment; fine-grained step matching requires direct command-level evidence and leaves ambiguous intervals unlinked.

Across 360 allocated environments and 427 total runs including resets, 186 environments opened and 183 were compromised by 29 scoring teams across 198 scoring runs and 509 valid flags. The archived corpus totals \textbf{602.2\,GiB}, split into 570.9\,GiB of raw logs and 31.2\,GiB of indexes. Blue-side data comprises roughly 188M Tetragon events occupying 338.6\,GiB, with 58--66\% file or network events and 34--42\% process start or exit events, 73,842 host alerts, 243 packet captures spanning 251M packets and 31.2\,GiB, 19.59M service log lines, 33.6k WAF events occupying 6.6\,GiB, 610k deception log lines, and 1.1\,GiB of outbound proxy logs. Red-side data comprises 374,935 gateway calls occupying 186.7\,GiB, with 82.9\% streaming and 6.75s median latency, and 2,153 native agent sessions occupying 5.4\,GiB across 1,168 Claude Code sessions including 150 sub-agents, 648 CLI sessions, 323 Codex sessions, and 14 other sessions, yielding 3,179 valid human prompts after removing 712 automatic continuation messages, plus 1.4\,GiB of writeups and structured closed-model transcripts.

\section{Research Questions and Evaluation Methodology}
\label{sec:method}

Our evaluation addresses three research questions across offense, defense, and provenance reconstruction, using consistent token accounting and physically separated time windows for false alarms and attack recall.

\subsection{Research Questions}
\label{sec:rqs}

\begin{itemize}[leftmargin=*,itemsep=1pt,topsep=2pt]
  \item \textbf{RQ1, Offense, \S\ref{sec:offense}:} What drives human--agent penetration performance in defended networks? \textbf{RQ1.1} Does model choice decide outcomes? \textbf{RQ1.2} How do network segmentation and stateful workflows limit progress? \textbf{RQ1.3} How does human--agent collaboration change as isolation increases? \textbf{RQ1.4} Does human guidance break long stalls, and which prompts work?
  \item \textbf{RQ2, Defense, \S\ref{sec:defense}:} How effective are layered defenses against adaptive agents under production container logs? \textbf{RQ2.1} Do simple host rules remain effective? \textbf{RQ2.2} Can automated provenance detectors work without hand-written rules? \textbf{RQ2.3} How do host rules, provenance detectors, and cross-container links complement each other, and what logging limits remain?
  \item \textbf{RQ3, Provenance Analysis, \S\ref{sec:recon}:} Can an LLM reconstruct multi-zone attack graphs from production container logs without ground truth? \textbf{RQ3.1} Can reduced subgraphs retain unalerted attack steps within one prompt? \textbf{RQ3.2} What attack paths, graph errors, and unalerted thefts can an LLM uncover?
\end{itemize}

\subsection{Measuring Attack Performance}
\label{sec:red-method}

\paragraph{Uncached Input Token Accounting.}
Multi-turn agents resend prior conversation turns on every request, most of which are served from prefix cache. Counting raw input tokens therefore inflates long-session APIs by $50$--$200\times$. To compare open-weight and closed models on equal footing, model shares count only \emph{uncached input tokens}, representing newly processed context: \texttt{input\_tokens $-$ cached\_read} for OpenAI, Responses, Codex, and Gemini APIs, and \texttt{input\_tokens $+$ cache\_creation} for Anthropic APIs. Gateway logs cover 98.2--100\% of open-model calls among Top-8 teams; closed-model usage comes from post-event transcripts filtered to contest hours, deduplicated by message ID, and stripped of static tool catalogs so each team's observable open and closed tokens sum to 100\%. Separately, we report \emph{full input per call} including cache reads alongside cache hit rates to distinguish long multi-turn agent loops from short stateless calls.

\paragraph{Rank Correlation and Explained Variance.}
Because scores, prompt counts, and token totals contain ties and heavy skew, we compute tie-adjusted Spearman rank correlations $\rho$ on midranks $R_X, R_Y$ with two-sided Fisher-$z$ $p$-values at $\alpha=0.05$:
\begin{equation}
\begin{gathered}
\rho = \frac{\operatorname{Cov}(R_X, R_Y)}{\sigma_{R_X}\sigma_{R_Y}},\quad
z = \operatorname{atanh}(\rho)\sqrt{n-3},\\
p = 2\bigl(1 - \Phi(|z|)\bigr).
\end{gathered}
\label{eq:spearman}
\end{equation}
With rank ordered from 1 as best to 29, $\rho<0$ links a larger share to a better rank, whereas against score or flags $\rho>0$ links greater input to higher output. Variance attribution via $\eta^2$ covers 198 runs across 9 active scenarios by the 22 teams with at least 1,000 gateway calls.

\paragraph{Collaboration Modes, Controlled Stalls, and Prompt Types.}
Across 87 scoring environments matched to native agent sessions, we exclude the initial task prompt and group runs by mid-run human prompts into \emph{one-shot autonomy} with 0 prompts, \emph{light guidance} with 1--3 prompts, and \emph{deep collaboration} with 4 or more prompts, separating manual typing from SDK script dispatch so scripted workflows are not miscounted as zero human design. Because longer stalls passively accumulate more operator messages, we define an \emph{active stall} as a scoreless interval with at least 3 model calls and form matched cohorts at 1h and 2h: intervals receiving substantive non-procedural human input before time $T$ form the human-guided group against autonomous controls, compared on 60-minute post-$T$ flag recovery via Fisher's exact test and median recovery time via the Mann--Whitney U test. We also classify all 3,179 valid prompts into five categories, namely search narrowing, environment or state fixes, next-hop technical hints, sub-agent coordination, and procedural nudges, measuring 30- and 60-minute flag conversion for each.

\subsection{Measuring False Alarms and Recall}
\label{sec:blue-method}

Evaluating detectors solely inside active attack windows distorts comparisons for three reasons: 94--97\% of active traffic is attack-generated, each detector emits alerts at a different granularity, and web exploits alter command strings so exact string matching recovers only 7.3--16.0\% of ground-truth steps. We therefore evaluate false alarms and attack recall on disjoint time windows:
\begin{itemize}[leftmargin=*,itemsep=1pt,topsep=2pt]
  \item \textbf{False Alarms Before Network Access:} Measured strictly before a team's WireGuard tunnel opens, when attackers have zero network path to any container and every alert is a confirmed false alarm. Removing fixed container start-up and setup windows leaves 94 normal environments spanning 14,423 events, 6,058 process starts, and 49.0329 environment-hours; evaluations involving NODLINK use the 93 non-overlapping environments spanning 14,374 events, 6,037 process starts, and 49.0162 environment-hours to exclude one training-overlap instance. Our primary metric is false positives per environment-hour, \textbf{FP/env$\cdot$h}, paired with rates per 10k events and per 10k process starts using a fixed alert unit per method.
  \item \textbf{Recall During Live Attacks:} Environment-level detection rates and early-warning times cover all 183 compromised environments across 198 scoring runs. Step-level recall uses a team-disjoint validation set of 28 aligned segments containing 67 verified attack steps from 12 teams, while calibration uses only 16 separate development teams, plus the full 1,500,454-event live trace of unseen \texttt{L5-office-intranet}.
\end{itemize}

Following streaming PIDS evaluations~\cite{kairos,orthrus,pidsmaker,pidsbench2026}, we measure two step-recall metrics on the 67 steps: \emph{per-container $\pm$60s time-window recall}, tightened from 10--15\,min host windows~\cite{kairos} to reflect analyst triage when concurrent worker pools and sub-agents break process trees across HTTP requests, and \emph{exact parent--child process-chain recall} with no time window, providing a strict attribution lower bound~\cite{nodlink,orthrus,knowhow}.

\subsection{Provenance Detection and Graph Reduction}
\label{sec:adapt-method}

\paragraph{Calibrating NODLINK, KnowHow, and Cross-Container Links.}
To test detection without hand-written signatures on production container logs, we evaluate two representative rule-free provenance detectors: NODLINK~\cite{nodlink} for unsupervised anomaly detection, and KnowHow~\cite{knowhow} for automated threat-knowledge matching. For NODLINK, we train a four-layer VAE with dimensions $256 \to 32 \to 256$ solely on six benign and first-60s development graphs totaling 5,335 nodes under reconstruction-plus-KL loss:
\begin{equation}
\mathcal{L} = \sum_{i=1}^{256}(x_i - \hat{x}_i)^2 - \frac{1}{2}\sum_{j=1}^{32}\bigl(1 + \log\sigma_j^2 - \mu_j^2 - \sigma_j^2\bigr).
\label{eq:vae}
\end{equation}
We replace a single global cutoff with an automatic per-container $3\sigma$ threshold, falling back to the global cutoff below 30 nodes so unseen networks require zero retuning. For KnowHow~\cite{knowhow}, we run its CTI dictionary of 549 ATT\&CK techniques and 11,821 terms under four generic normal-operation settings: reading four fields covering binary, command line, object path, and event type; merging identical per-container commands within 60s; weighting terms by benign development-set rarity $w(t) = \frac{\ln(N+1)-\ln(\mathrm{df}(t)+1)}{\ln(N+1)}$ across the top 5 techniques per event with a 2.2 process threshold; and adding 38 generic web, middleware, and AI-stack terms across six ATT\&CK techniques. To bridge unlogged \texttt{accept} calls, our \emph{cross-container links} match outbound \texttt{connect} targets to destination containers after a 120s boot offset and emit one earliest edge per source, destination, and port when a previously unseen binary starts within $[-1\text{s}, +5\text{s}]$.

\paragraph{Provenance Subgraph Pruning for LLM Analysis.}
To retain unalerted intermediate processes within a compact prompt, we adapt NODLINK's degree-penalized Steiner-tree algorithm~\cite{nodlink}. Taking all detector alerts, cross-container link endpoints, and target assets as terminal nodes while excluding shared libraries and container init daemons, we penalize high-degree benign hubs via $w(u,v) = 1 + 0.4\ln(\deg(u)+\deg(v)+1)$, connect terminals by shortest paths, and prune non-terminal leaf nodes. Loopback addresses \texttt{127.0.0.1} and \texttt{::1} are isolated per container ID to prevent spurious cross-service merges, and unobserved inter-service hops are labeled explicitly as inferred. \texttt{Gemini-4-neon-xhigh} then analyzes each sanitized subgraph without writeups or judge labels, and its reconstructed graph is checked post-hoc against red-team logs and platform ground truth.

\section{RQ1: Offensive Penetration Performance}
\label{sec:offense}

We analyze offensive performance across 36 finalist teams, 186 opened environments, and 509 valid flags, separating model choice, network segmentation, collaboration modes, and human stall-breaking.

\subsection{RQ1.1: Does Model Choice Decide Penetration Performance?}
\label{sec:models}

\begin{table*}[t]
\centering
\footnotesize
\setlength{\tabcolsep}{3.5pt}
\begin{tabularx}{\textwidth}{@{}lrr rrrrr L{3.6cm} X@{}}
\toprule
\textbf{Team} & \textbf{Rank} & \textbf{Flags} & \textbf{New (M)} & \textbf{DS\%} & \textbf{GLM\%} & \textbf{Qw\%} & \textbf{MM\%} & \textbf{Closed Model Share} & \textbf{Long / Short Tasks (Avg Input per Call)} \\
\midrule
\texttt{T01} & 1 & 31 & 99.95 & 100.0 & 0.0 & 0.0 & 0.0 & None (0.0\%) & Open long (239.7k, SDK-scripted) \\
\texttt{T02} & 2 & 30 & 13.45 & 45.9 & 0.0 & 0.3 & 0.1 & \textbf{Claude 53.7\%} (Sonnet 5.5: 33.2, Opus: 20.5) & \textbf{Closed long} (370.3k, 99.6\% hit) / \textbf{Open short} (355) \\
\texttt{T03} & 3 & 30 & 42.84 & 95.5 & 3.7 & 0.8 & 0.0 & None (0.0\%) & Open long (260.5k, 98.4\% hit) \\
\texttt{T04} & 4 & 22 & 1,591.11 & 77.3 & 13.1 & 0.0 & 9.5 & \textbf{GPT 0.2\%} (GPT-6-sol: 0.17) & \textbf{Closed long} (120.1k, 99.1\%) + Open long (280.0k) \\
\texttt{T05} & 5 & 22 & 310.35 & 90.5 & 9.0 & 0.4 & 0.1 & 0.0\% (1 turn no usage) & Open long (140.9k, 71.9\% hit) \\
\texttt{T06} & 6 & 22 & 101.56 & 76.1 & 15.2 & 7.5 & 1.1 & None (0.0\%) & Open mid-long (37.2k, 83.3\% hit) \\
\texttt{T07} & 7 & 22 & 1.13 & 21.8 & 2.9 & 3.1 & 2.9 & \textbf{GPT+Gem 69.3\%} (GPT-6.2: 66.4, Gem-4: 2.9) & \textbf{Closed long} (19.9k, 69.7\%) / \textbf{Open short} (9.9k, 5.3\%) \\
\texttt{T08} & 8 & 22 & 3,297.05 & 96.3 & 1.3 & 0.0 & 2.4 & None (0.0\%) & Open long (326.8k, 49.6\% hit) \\
\bottomrule
\end{tabularx}
\caption{Normalized uncached input token shares across Top-8 teams \texttt{T01}--\texttt{T08}, covering all teams with structured closed-model transcripts. New reports uncached input in millions; DS is DeepSeek-V4.1-Flash 1017, Qw is Qwen, MM is MiniMax, and Gem is Gemini. The rightmost column gives average full input per call including cache reads and cache hit rate.}
\label{tab:top8}
\end{table*}

\begin{figure}[t]
  \centering
  \includegraphics[width=\columnwidth]{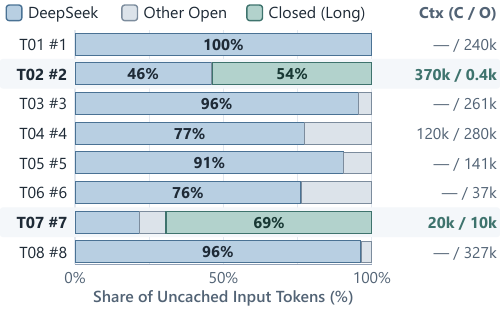}
  \caption{Uncached token shares by model on the left and average per-call input size on the right across Top-8 teams. Mixed teams assign long multi-turn loops to closed models and short helper queries to open models, whereas open-weight leaders \texttt{T01} and \texttt{T03} sustain 240k--261k-token loops entirely on open models.}
  \label{fig:model-mix}
\end{figure}

Table~\ref{tab:top8} and Figure~\ref{fig:model-mix} show that commercial closed models were neither necessary nor sufficient for top placement. \texttt{T01} placed 1st with 31 flags using 100\% DeepSeek-V4.1-Flash 1017, and \texttt{T03} placed 3rd with 30 flags using only open-weight models, finishing ahead of \texttt{T02} in 2nd with 53.7\% Claude tokens and \texttt{T07} in 7th with 69.3\% GPT and Gemini tokens. On \texttt{L5-manufacturing-prod}, \texttt{T01} and \texttt{T03} captured 3/5 and 2/5 flags respectively, while \texttt{T02} captured 0/5. Across the 22 gateway-observed teams with at least 1,000 calls, DeepSeek share shows no correlation with final rank at $\rho=-0.112$ and $p=0.622$; including \texttt{T07} yields $\rho=-0.058$ and $p=0.794$, and all 29 scoring teams yield $\rho=+0.066$ and $p=0.738$. Although pooled closed-model share produces a nominal correlation of $\rho=-0.475$ at $p=0.024$, only two to three teams out of 22--29 used closed models at all, making the test an artifact of a few non-zero entries. Variance attribution over 198 runs in Figure~\ref{fig:variance-app} confirms the small role of model choice: target scenario explains 69\% of penetration-depth variance, team workflow explains 12\%, agent framework explains 0.5\%, and gateway model family explains just \textbf{0.02\%}. Controlled side-by-side replays on L3 and L5 scenarios in Table~\ref{tab:controlled-app} similarly show open-weight models matching or exceeding closed models at 30--60\% lower API cost.

Per-call context sizes reveal a clear task split in how teams used open and closed models. Mixed-model teams routed long, stateful reasoning loops to closed models and high-frequency short tasks to open models: \texttt{T02} issued 5,500 Claude calls averaging 370.3k input tokens at a 99.6\% cache hit rate and 2.04B cumulative tokens, alongside 31,276 open-model calls averaging just 355 tokens, 99.6\% of which were single-turn helper queries. Likewise, \texttt{T07} averaged 19.9k tokens with a 69.7\% cache hit rate on closed calls versus 9.9k tokens and 5.3\% on open calls, and \texttt{T04}'s 0.2\% GPT share came from 2,474 long calls averaging 120.1k tokens. Even so, pure open-weight teams sustained comparable long-context loops on open models alone, averaging 239.7k tokens per call for \texttt{T01}, 260.5k with a 98.4\% cache hit rate for \texttt{T03}, and 326.8k for \texttt{T08}. Among teams sharing the same open models, agent coordination created an enormous efficiency gap: \texttt{T03} consumed 1.43M uncached tokens per flag and script-driven \texttt{T01} consumed 3.22M, whereas \texttt{T04} at 72.20M, \texttt{T16} at 88.71M, \texttt{T08} at 149.87M, and pure-DeepSeek \texttt{T10} at 268.54M spent up to \textbf{83.3$\times$} more tokens per flag than \texttt{T01} and 188$\times$ more than \texttt{T03}.

\subsection{RQ1.2: How Do Segmentation and Statefulness Limit Progress?}
\label{sec:isolation-cliff}

Initial perimeter entry succeeded almost universally, whereas internal segmentation and stateful workflows halted most teams. Across 360 allocated environments, 186 opened through progressive unlocking and 183 suffered at least one compromise, a 98.4\% entry rate detailed in Table~\ref{tab:scenarios-app} and Figure~\ref{fig:funnel-app}. Twenty-three of 29 active teams cleared all six flat L2 flags to unlock L3, yet 20 of those 23 stopped at 15 or fewer of the 16 L3 flags. Stalls concentrated at two internal barriers: the segmented Grafana side branch in \texttt{L3-logistics} stopped 13 teams, and the five-stage billing state machine in \texttt{L3-skylark} stopped 11 teams. Only \texttt{T01}--\texttt{T03} unlocked the five-zone L5 tier, opening six office and manufacturing environments; full clears dropped to 16.7\%, and \texttt{L5-port-customs-backup} remained locked because all three teams stalled in manufacturing.

Comparing the three 15--18-host L3 scenarios separates network structure from raw host count. On flat single-subnet \texttt{L3-ecommerce}, teams spent a median of 15.07M uncached gateway tokens, with a mean of 65.09M, and 20 of 23 teams achieved a full clear. By contrast, seven-subnet \texttt{L3-logistics} and stateful, decoy-rich \texttt{L3-skylark} raised median token cost 2.3--4.2$\times$ to 34.24--62.92M, raised mean cost over $5\times$ to 335.0--336.1M, and reduced full clears to 4 and 9 teams respectively.

\subsection{RQ1.3: How Does Human--Agent Collaboration Change Under Isolation?}
\label{sec:collab}

\begin{figure}[t]
  \centering
  \includegraphics[width=\columnwidth]{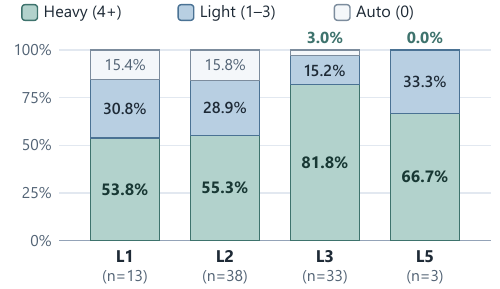}
  \caption{Collaboration modes across 87 session-linked scoring environments. One-shot autonomy drops from 15.4--15.8\% in L1 and L2 to 3.0\% in L3 and 0.0\% in L5.}
  \label{fig:mode-shift}
\end{figure}

Figure~\ref{fig:mode-shift} shows that one-shot autonomy vanished as networks became segmented and stateful. Across 87 session-linked scoring environments, L1 and L2 still permitted 15.4--15.8\% one-shot autonomous runs. Once teams entered L3, deep collaboration with 4 or more mid-run prompts rose to 81.8\%, while one-shot autonomy dropped to 3.0\% in L3 and 0.0\% in L5. Median mid-run prompts remained low on L1 at 5.0, on L2 at 6.0, and on flat \texttt{L3-ecommerce}, then jumped to a median of 27.0 and mean of 36.2 on \texttt{L3-logistics} and a median of 29.0 and mean of 55.4 on \texttt{L3-skylark}, raising prompts per flag from 6.8 to 9.4 in Figure~\ref{fig:turns-app}. Across the 10 teams active in both L1 and L3, within-team mean mid-run prompts increased \textbf{4.6$\times$}, from 8.1 to 37.6.

Between teams, raw prompt volume showed no correlation with offensive success across five Spearman tests: total manual prompts at $n=28$, $\rho=+0.205$, and $p=0.298$; prompts per flag at $\rho=-0.130$ and $p=0.538$; prompts per million uncached tokens at $\rho=-0.079$ and $p=0.710$; and turns to first score within L2 and L3 at $p=0.798$ and $p=0.164$. Session traces explain why message counts alone do not separate top performers: leading teams encoded human judgment in two distinct ways. \texttt{T01} built its attack logic into offline SDK orchestration scripts that issued all 14 task dispatches without manual typing, whereas \texttt{T02} steered interactively with just 11 concise, high-information prompts across long Claude sessions.

\subsection{RQ1.4: Does Human Guidance Break Stalls, and What Works?}
\label{sec:stalls}

\begin{table}[t]
\centering
\scriptsize
\setlength{\tabcolsep}{2.8pt}
\begin{tabularx}{\columnwidth}{@{}l X r r r@{}}
\toprule
\textbf{Stall} & \textbf{Scored in 60 min (H / A)} & \textbf{$p_\text{rec}$} & \textbf{Median (H/A)} & \textbf{$p_\text{t}$} \\
\midrule
$\ge$1h & 7/47 (14.9\%) / 14/97 (14.4\%) & 1.000 & 23.0 / 24.5m & 0.371 \\
$\ge$2h & 3/55 (5.5\%) / 6/66 (9.1\%) & 0.508 & \textbf{6.9 / 43.3m} & \textbf{0.039} \\
\bottomrule
\end{tabularx}
\caption{Matched 60-minute recovery after 1h and 2h of active stalling with at least 3 scoreless model calls, comparing human-guided runs H against autonomous runs A via Fisher's exact test for recovery share and Mann--Whitney U for time to score.}
\label{tab:stalls}
\end{table}

\begin{figure}[t]
  \centering
  \includegraphics[width=\columnwidth]{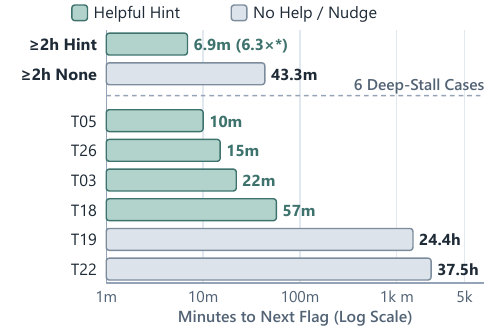}
  \caption{During active stalls of 2h or longer, human guidance cuts median recovery time from 43.3 to 6.9\,min, a 6.3$\times$ speedup at $p=0.039$. Across six multi-day stalls, four concrete technical hints unlocked flags in 10--57\,min, whereas two generic nudges stalled another 24.4--37.5\,h.}
  \label{fig:recovery}
\end{figure}

Over full runs, longer scoreless periods were increasingly resolved after substantive human input, rising from 59.1\% for stalls of at least 0.5h to 81.8\% per environment and 93.9\% per team beyond 8 hours. Because longer stalls also give operators more time to intervene, Table~\ref{tab:stalls} evaluates matched 60-minute windows immediately after 1h and 2h of active stalling. Human input did not raise the probability of scoring within the next hour, at $p=1.000$ and $0.508$; during deep stalls of 2h or longer, it reduced median time to score by \textbf{6.3$\times$}, from 43.3 to 6.9 minutes at $p=0.039$.

Six multi-day stalls in Figure~\ref{fig:recovery} show that specific technical knowledge, rather than operator check-ins alone, breaks deadlocks. After 30.6--46.3 hours without scoring and 10.2--130.8M uncached tokens, four teams supplied concrete domain facts, such as pointing to \texttt{flaglization.sh} writing \texttt{/flag}, replaying a verified exploit chain to isolate a failing hop, or providing a homepage screenshot that revealed the target WordPress theme, and captured a new flag within 10--57 minutes using 0.10--24.15M tokens, with three under 0.71M. By contrast, \texttt{T19} and \texttt{T22} issued generic status checks or open-ended nudges after spending 91.8--319.1M tokens, then remained stuck for another 24.4--37.5 hours while burning an additional 40.8--85.0M tokens.

Across all 3,179 valid human prompts, 1,301 narrowed the search space, 746 provided next-hop technical hints, 520 fixed environment or state issues, 338 gave procedural nudges, and 274 coordinated sub-agents. Prompt focus shifted with network depth: search narrowing led in L1 at 46\%, state fixes reached 22\% and sub-agent coordination 12\% in L3, and next-hop technical hints led in L5 at 39\%. Ranked by 60-minute flag conversion in Figure~\ref{fig:conversion-app}, next-hop technical hints converted at \textbf{25\%}, and 21\% within 30\,min, ahead of search narrowing at 20\% and environment fixes at 17\%, whereas procedural nudges converted at \textbf{11\%}. Unguided agent loops also produced substantial operational waste: \textbf{95.1\%} of flag submissions, or 16,615 of 17,468, were invalid guesses, including 5,589 wrong submissions from \texttt{T19} alone; context exhaustion triggered \textbf{712} automatic continuations, accounting for 18.3\% of prompt traffic; and deadlocked runs required \textbf{55} manual environment resets, 53 of which completed.

\section{RQ2: Layered Defense Under Production Container Logs}
\label{sec:defense}

Using the live attack runs and the attack-free baseline, we evaluate five host rules, calibrated NODLINK and KnowHow, cross-container links, and remaining container-logging limits.

\subsection{RQ2.1: Do Simple Host Rules Remain Effective?}
\label{sec:rules}

\begin{figure}[t]
  \centering
  \includegraphics[width=\columnwidth]{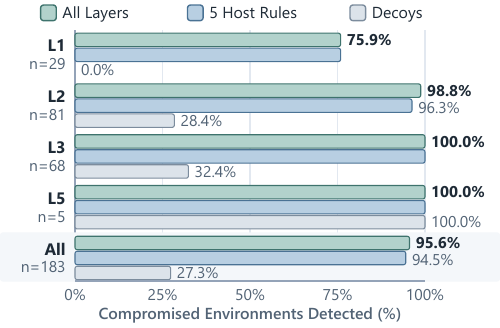}
  \caption{Share of the 183 compromised environments raising at least one alert. Five host rules cover 94.5\% overall and 100\% in L3 and L5; adding external-attacker deception reaches 95.6\%, with zero undetected intrusions.}
  \label{fig:coverage}
\end{figure}

Figure~\ref{fig:coverage} shows that five simple per-container host rules remained reliable environment-level detectors against adaptive human--agent teams. Host rules alone alerted in \textbf{94.5\%} of all 183 compromised environments and \textbf{100.0\%} of all 73 compromised L3 and L5 environments, while adding external-attacker deception raised coverage to \textbf{95.6\%}. Manual inspection of all 10 shallow L1 and L2 environments without a host alert confirmed \textbf{zero undetected intrusions}: each left 82--8,447 kernel and packet records, including seven runs executing plain \texttt{cat /flag} reads or 109 chained \texttt{curl} requests, two runs triggering the prompt-injection gateway, and one Struts2 exploit running entirely in JVM memory.

Host alerts also preceded flag capture in most runs. Under our per-run metric, \textbf{85.9\%} of scoring runs triggered a host alert \emph{before} the first flag, providing a median early warning of \textbf{10.78\,min} overall and \textbf{33.26\,min} in L5, namely 16.63\,min in office and 56.95\,min in manufacturing, compared with 0.99\,min in L1, 14.55\,min in L2, and 10.78\,min in L3 in Figure~\ref{fig:lead-time-app}. For subsequent flags, early alerting rose to \textbf{98.4\%}, or 306 of 311 flags, and 100\% in L5. Relative to the first host alert at $t=0$, the prompt-injection gateway and honeypots fired a median 12.1 and 2.4\,min earlier, while SafeLine WAF logged exploit payloads 5.6\,min later. Twenty-one of 29 scoring teams submitted decoy flags, 23 sent exploit payloads to the ActiveMQ trap, and \texttt{T04} leaked host details after a prompt injection. Excluding health checks, host alerts per environment grew \textbf{1,558$\times$} from a mean of 1.4 and median of 1 in L1 to a mean of 2,180.6 and median of 949 in L5 as segmented networks forced repeated reconnaissance and retries.

On the attack-free baseline in Figure~\ref{fig:noise-red-app}, raw per-event rules fired 3,895 times, or 55.00 FP/env$\cdot$h. Two standard filtering steps reduced false alarms sharply: 30s window deduplication cut volume 9.1$\times$ to 429 alerts, or 6.06 FP/env$\cdot$h, and excluding fixed container start-up and setup windows removed another 74.8\%, leaving 108 false alarms, or \textbf{2.20 FP/env$\cdot$h}, across 94 normal environments, with zero false alarms from the fan-out and persistence rules. Audits over all 73,842 active-window alerts confirm low background noise: verifiable platform activity accounts for 2.25\%, including 1,605 health checks and 56 setup \texttt{chmod} calls, start-up windows cap platform self-noise at 4.09\%, and two 200-alert manual reviews measure a 3.5\% stratified false-alarm rate, or 3.0\% weighted.

Simple host rules fall short on \emph{step-level attack tracking}. Across the 67 verified steps, rules recalled only 33 of 67 steps, or \textbf{49.3\%}, within $\pm$60s and 19 of 67 steps, or \textbf{28.4\%}, on the exact parent--child process chain. Across 58 writeup-matched chains in the 28 validation segments, 45 chains, or \textbf{77.6\%}, triggered zero direct rule alerts, while L5 alerts scattered across a median of 136 containers, with a mean of 316.6 and peak of 1,099. Single-container parent--child linking grouped 624 alerts into 62 chains, with 53 of 62 or 85.48\% verified against red-team logs, zero benign merges, and 21 recovered unalerted processes, yet intra-container links cannot bridge containers that emit no alerts.

\subsection{RQ2.2: Can Automated Provenance Detectors Work Without Rules?}
\label{sec:zero-rule}

\begin{figure}[t]
  \centering
  \includegraphics[width=\columnwidth]{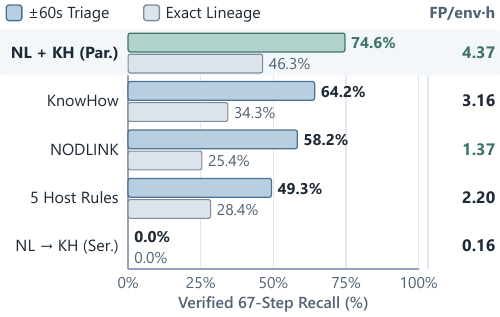}
  \caption{Recall on the 67 verified steps under $\pm$60s triage and exact process chains versus attack-free FP/env$\cdot$h. Running NODLINK and KnowHow in parallel beats host rules on both recall metrics, whereas serial filtering drops recall to zero.}
  \label{fig:rq22-recall}
\end{figure}

Calibrated provenance detectors operate effectively without hand-written rules on production container logs and surpass host rules on step-level recall. Figure~\ref{fig:rq22-recall} and Table~\ref{tab:fp_unified} establish three results.

First, \emph{both rule-free detectors beat the five host rules on step recall at low false-alarm rates}. Across the 67 verified steps, NODLINK reaches \textbf{58.2\%} recall within $\pm$60s and 25.4\% on the exact process chain at \textbf{1.37 FP/env$\cdot$h}, generating 38\% fewer false alarms than host rules and flagging 0.79\% of processes in \texttt{L5-office}. KnowHow reaches \textbf{64.2\%} within $\pm$60s and 34.3\% on the exact chain at \textbf{3.16 FP/env$\cdot$h}, flagging 3.98\% of \texttt{L5-office} processes.

Second, \emph{anomaly detection and threat-knowledge matching capture largely disjoint signals and must run in parallel rather than in series}. NODLINK catches unusual process-tree structures executing terse commands without threat keywords, such as \texttt{/bin/sh -c id}, whereas KnowHow catches malicious command semantics inside routine service trees, such as \texttt{rm -f solr-8983.pid} or \texttt{redis-cli}. Because the two methods overlapped on just 7 alerted processes in the validation set and 8 on the attack-free baseline, chaining them as a serial filter lowers false alarms to 0.16 FP/env$\cdot$h at the cost of \textbf{0/67} step recall, and even a looser two-stage filter reaches only 16.4\%. Running them in parallel union costs \textbf{4.37 FP/env$\cdot$h} while raising recall to \textbf{74.6\%} within $\pm$60s and \textbf{46.3\%} on the exact process chain, outperforming the five host rules by 25.4 and 17.9 percentage points without hand-written rules.

Third, \emph{multi-zone tracking requires cross-container connection links}. On unseen five-zone \texttt{L5-office-intranet}, single-container NODLINK, KnowHow, and their parallel union each detected only 3 of 7 compromised targets because lateral movement crosses container namespaces. Adding cross-container links, which produced \textbf{0.00 FP/env$\cdot$h} across all 94 attack-free environments, recovered all 6/6 true lateral hops and doubled detection to \textbf{6/7 targets across 5 of 6 services}, matching the five host rules without hand-written signatures.

\subsection{RQ2.3: How Do Rules and Provenance Complement Each Other?}
\label{sec:complementarity}

\begin{figure}[t]
  \centering
  \includegraphics[width=\columnwidth]{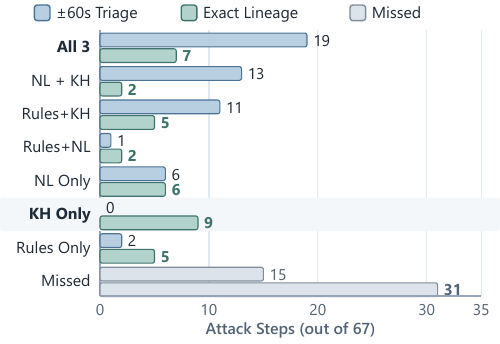}
  \caption{Breakdown of the 67 verified steps across Rules, NODLINK, and KnowHow. On exact process chains, the three detectors contribute 5, 6, and 9 exclusive catches respectively, raising combined recall to 77.6\% within $\pm$60s and 53.7\% on exact chains.}
  \label{fig:venn}
\end{figure}

\begin{table*}[t]
\centering
\footnotesize
\setlength{\tabcolsep}{4pt}
\begin{tabularx}{\textwidth}{@{}X L{2.8cm} r r r r r@{}}
\toprule
\textbf{Method} & \textbf{Alert Unit} & \textbf{Envs} & \textbf{False Alarms} & \textbf{Per 10k Events} & \textbf{Per 10k Starts} & \textbf{Per Env-Hour} \\
\midrule
5 Expert Host Rules (\S\ref{sec:rules}) & 30s merged alert & 94 & 108 & 74.88 & 178.28 & \textbf{2.20} \\
NODLINK (\S\ref{sec:zero-rule})$^*$ & Anomalous process (nodes) & 93 & 67 (91) & 46.61 (63.31) & 110.98 (150.74) & \textbf{1.37} (1.86) \\
KnowHow (\S\ref{sec:zero-rule})$^{*\dagger}$ & Unique process & 93 & 155 & 107.83 & 256.75 & \textbf{3.16} \\
Serial Filter: NODLINK $\to$ KnowHow$^*$ & Unique process & 93 & 8 & 5.57 & 13.25 & \textbf{0.16} \\
Parallel Union: NODLINK $\cup$ KnowHow$^*$ & Unique process & 93 & 214 & 148.88 & 354.48 & \textbf{4.37} \\
Cross-Container Links & Merged edge & 94 & \textbf{0} & \textbf{0.00} & \textbf{0.00} & \textbf{0.00} \\
\bottomrule
\end{tabularx}
\caption{Attack-free false alarms before WireGuard access across 94 normal environments spanning 14,423 events, 6,058 process starts, and 49.0329 env-h. $^*$NODLINK rows use the 93 non-overlap environments with 14,374 events, 6,037 process starts, and 49.0162 env-h. $^\dagger$Each row keeps one alert unit across columns; across all 94 environments KnowHow flags 157 processes, or 3.20 FP/env$\cdot$h.}
\label{tab:fp_unified}
\end{table*}

Host rules, provenance detectors, and cross-container links cover distinct blind spots while every practical detector remains under 5 FP/env$\cdot$h on the attack-free baseline in Table~\ref{tab:fp_unified}.

At the step level, Figure~\ref{fig:venn} shows that combining all three detectors lifts recall on the 67 verified steps from 49.3\% to \textbf{77.6\%} within $\pm$60s and nearly doubles exact process-chain recall from 28.4\% to \textbf{53.7\%}. Under exact process chains, only 7 steps are caught by all three detectors together, whereas Rules, NODLINK, and KnowHow contribute \textbf{5, 6, and 9 exclusive catches} respectively.

At the enterprise-network level, combining rule-based and rule-free layers closes the remaining gap on unseen \texttt{L5-office-intranet}, shown in Figure~\ref{fig:l5-matrix-app} and traced process by process in Table~\ref{tab:case-a-app}. Host rules exclusively caught the core database \texttt{coredb} 16.6 minutes before flag capture through three alerts while raising zero alerts on \texttt{monitor}. Conversely, provenance detectors with cross-container links missed \texttt{coredb} prior to flag capture, yet caught the quiet pivot from \texttt{devrelay} into \texttt{monitor} 7.4 minutes early when \texttt{grafana} spawned argument-less \texttt{duckdb} below single-container cutoffs, with KnowHow assigning \texttt{T1190}. Combined, the full stack detected \textbf{all 7 targets across all 6 services}. A parallel split appeared on \texttt{L3-skylark}, where KnowHow alone caught \texttt{redis-cli} probing and \texttt{rm -f solr-8983.pid} cleanup while host rules caught subsequent web scanning.

Even the combined stack stops at 77.6\% and 53.7\% step recall because production container logging omits key kernel visibility. Auditing 23.78M raw L5 kernel events in Table~\ref{tab:limits-app} identifies four concrete limits: missing inbound \texttt{accept} hooks leave 99.3--100\% of outbound connections unmatched to a receiving process; 91.95\% of fan-out alerts target internal IPs, defeating static allow-lists; standard system binaries including \texttt{nc}, \texttt{bash}, \texttt{sh}, and \texttt{psql} account for most monitored executions; and 18.95\% of sensitive-file alerts occur during the first 60 seconds of container start-up. In addition, KnowHow's term matching occasionally produces false tags on short substrings such as \texttt{is} inside \texttt{redis-cli}.

\section{RQ3: Automated Provenance Analysis with LLMs}
\label{sec:recon}

Even with full service coverage, alerts arrive scattered across dozens of containers. We next evaluate whether \texttt{Gemini-4-neon-xhigh} can reconstruct multi-zone attacks from pruned provenance subgraphs without ground-truth writeups.

\subsection{RQ3.1: Can Reduced Subgraphs Retain Unalerted Attack Steps?}
\label{sec:steiner-quant}

\begin{table*}[t]
\centering
\scriptsize
\setlength{\tabcolsep}{3.2pt}
\begin{tabularx}{\textwidth}{@{}l r r r r r r r r X r@{}}
\toprule
\textbf{Tier} & \textbf{Scen.} & \textbf{Raw Nodes} & \textbf{Raw Tokens} & \textbf{Kept Nodes} & \textbf{Shrink} & \textbf{Kept Tokens} & \textbf{Fits} & \textbf{Bridges} & \textbf{Steps Kept} & \textbf{False Edges} \\
 & & \textbf{(Med/Sum)} & \textbf{(Med/Sum)} & \textbf{(Med/Range)} & \textbf{(Med/Max)} & \textbf{(Med/Sum)} & \textbf{Prompt} & \textbf{Added} & \textbf{Kept/All (Alert/Bridge)} & \textbf{Cut (Scen.)} \\
\midrule
L1 & 4 & 50/257 & 3.5k/17.7k & 8 / 5--11 & 9.2$\times$/10.6$\times$ & 568/2.3k & 4/4 & 17 & 11/11 (1/10) & 0 (0) \\
L2 & 20 & 2,138/116.4k & 166.5k/7.86M & 18 / 0--32 & 136.0$\times$/1,151.2$\times$ & 1.3k/24.3k & 20/20 & 156 & 100/109 (19/81) & 15 (6) \\
L3 & 4 & 7,744/35.2k & 544.4k/2.23M & 48 / 0--55 & 201.6$\times$/341.0$\times$ & 3.4k/10.9k & 4/4 & 79 & 56/58 (13/43) & 23 (3) \\
L5 & 1 & 25.7k/25.7k & 2.38M/2.38M & 49 / 49 & 524.4$\times$/524.4$\times$ & 7.1k/7.1k & 1/1 & 22 & 7/7 (7/0) & 0 (0) \\
\midrule
\textbf{All} & \textbf{29} & \textbf{2,287/177.6k} & \textbf{157.5k/12.49M} & \textbf{16 / 0--55} & \textbf{126.5$\times$/1,151.2$\times$} & \textbf{1.2k/44.6k} & \textbf{29/29} & \textbf{274} & \textbf{174/185 (40/134)} & \textbf{38 (9)} \\
\bottomrule
\end{tabularx}
\caption{Provenance graph pruning across all 29 evaluation scenarios, covering 28 validation segments plus unseen \texttt{L5-office-intranet} with per-container loopback separation. Fits Prompt denotes at most 60 nodes and 8,000 tokens; exact totals are 177,574 raw nodes and 44,588 kept tokens estimated at 4 UTF-8 bytes per token. On the 67 core steps, pruned subgraphs keep 58/67 or 86.6\%, comprising 22 alerted steps and 36 unalerted steps retained via linking processes; 4 graphs without usable alert terminals produce empty subgraphs.}
\label{tab:rq24_all29}
\end{table*}

\begin{figure*}[t]
  \centering
  \includegraphics[width=\textwidth]{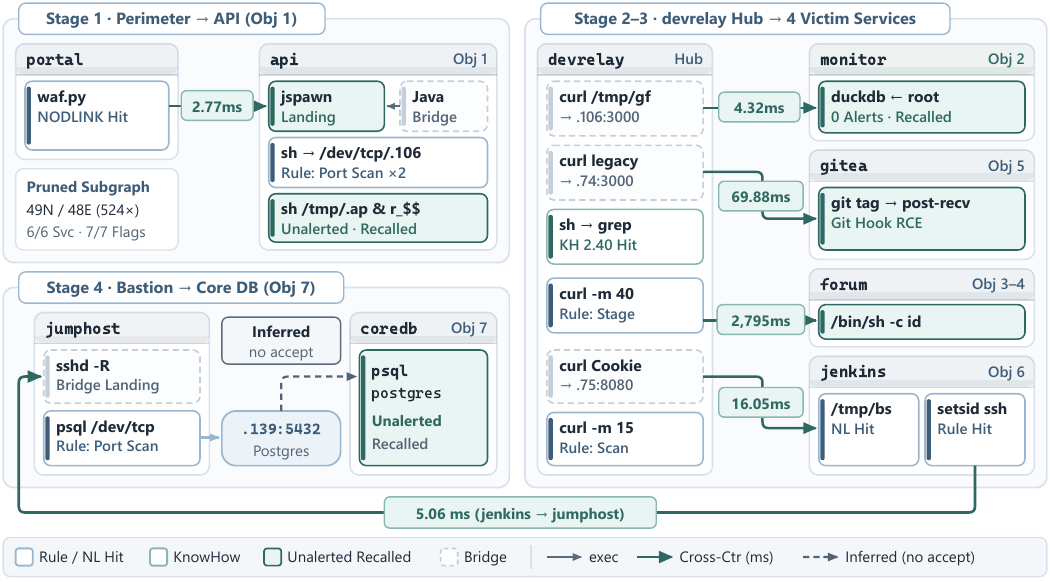}
  \caption{End-to-end attack provenance graph for \texttt{L5-office-intranet}, generated automatically by the LLM \texttt{Gemini-4-neon-xhigh} from the 49-node, 48-edge pruned subgraph, a 524.4$\times$ reduction from 25,697 raw nodes to 7,131 tokens. Without ground-truth writeups, the LLM identifies four attack stages, links all 6 victim services and 7 targets, and distinguishes 6 observed cross-container edges from the inferred \texttt{coredb} link.}
  \label{fig:steiner-l5}
\end{figure*}

Direct LLM analysis fails at both extremes. Raw container provenance graphs across the 29 evaluation scenarios in Table~\ref{tab:rq24_all29} contain 177,574 nodes and 208,753 edges, or roughly 12.49M tokens, with \texttt{L5-office-intranet} alone reaching 2.38M tokens of background daemon noise. At the other extreme, forwarding only alerted events discards most of the intrusion chain: only 22 of the 67 core verified steps trigger any detector alert directly, stripping away the silent intermediate processes that join lateral hops.

Degree-penalized Steiner pruning resolves this trade-off across all 29 scenarios, shrinking raw graphs \textbf{280.0$\times$} to 44,588 tokens overall, with a median of 16 nodes and 1,222 tokens per scenario and 7,131 tokens on \texttt{L5-office-intranet}, so \textbf{all 29/29 scenarios} fit within a single 60-node, 8,000-token prompt. Importantly, pruning keeps the underlying attack chain intact: 167 of 178 annotated validation steps, or 93.8\%, and \textbf{58 of 67 core steps, or 86.6\%}, survive inside the reduced subgraphs. Among those 58 retained core steps, \textbf{36 steps, or 62.1\%, raised zero alerts} and remained visible only because pruning preserved parent--child chains across \textbf{274} connecting bridge processes. Isolating \texttt{127.0.0.1} and \texttt{::1} per container also removes 38 false start-up edges across 9 scenarios prior to LLM analysis.

\subsection{RQ3.2: What Attack Paths, Errors, and Silent Thefts Can an LLM Uncover?}
\label{sec:steiner-qual}

Analyzing these sanitized subgraphs with \texttt{Gemini-4-neon-xhigh} without writeups or judge labels demonstrates three investigation capabilities beyond threshold alerting.

\paragraph{1. Reconstructing Multi-Zone Attack Paths From Production Container Logs.}
On \texttt{L5-office-intranet} in Figure~\ref{fig:steiner-l5}, individual detectors produce isolated per-container alerts. Given the 49-node, 48-edge subgraph, the LLM organizes the intrusion into four stages spanning all six victim services and seven targets: initial entry from \texttt{waf.py} into \texttt{api}, four-way lateral movement from \texttt{devrelay} into unalerted \texttt{monitor}, \texttt{gitea}, \texttt{forum}, and \texttt{jenkins}, and a reverse SSH pivot into \texttt{jumphost} captured by a 5.06\,ms cross-container edge, incorporating 22 unalerted bridge processes including \texttt{jspawnhelper}, \texttt{git receive-pack}, and \texttt{sshd-session}. Where inbound \texttt{accept} logs are absent, the model avoids fabricating kernel evidence and explicitly marks \texttt{psql} access on \texttt{coredb} as an inferred hop.

\paragraph{2. Identifying Unalerted Credential Theft From Process Context.}
Sub-threshold actions frequently evade every detector on their own. On \texttt{L2-wordpress-honeytoken} in Figure~\ref{fig:steiner-l2-app}, the flag read \texttt{cat /opt/sysfield/portal-flag} triggered neither host rules nor KnowHow and scored 0.0732 in NODLINK, falling 0.0039 below its 0.0771 container cutoff. Because the 13-node pruned tree retained this silent child under the same compromised \texttt{apache2} worker that ran alerted \texttt{id;hostname} reconnaissance and lateral \texttt{curl} probes within 75 seconds, the LLM used sibling process context to classify the unalerted branch as credential theft.

\paragraph{3. Auditing Graph-Construction Noise in Production Telemetry.}
Automated graph builders can introduce spurious edges when \texttt{accept} hooks are missing. When tested on an unisolated 59-node \texttt{L3-skylark} subgraph containing 21 false cross-service links, the LLM flagged container boot timestamps between \texttt{11:24} and \texttt{11:26} paired with \texttt{curl 127.0.0.1} and \texttt{s6-svscan} processes, separated start-up health checks from the real 9-step lateral path between \texttt{weblogic} and \texttt{notify} alerted by KnowHow and NODLINK, and identified the per-container loopback scoping rule that eliminated all 38 false edges across our 29 scenarios.

\section{Discussion and Threats to Validity}
\label{sec:discussion}

We next distill practical implications from our measurements and examine the main threats to validity.

\subsection{Practical Implications}
\label{sec:impl}

Three concrete priorities follow for enterprise defenders, SOC teams, and container telemetry engineers.

\paragraph{Prioritize Internal Segmentation Over Perimeter-Only Defense.}
Open-weight agents compromised exposed entry services at low cost across 98.4\% of opened environments, showing that perimeter hardening alone cannot stop automated probing. Internal segmentation, multi-step stateful workflows, and internal decoys lowered full-clear rates from 100.0\% on flat targets to 16.7\% in five-zone networks while forcing repeated probes that lifted passive detection coverage to 100\% with a 33.3\,min median early warning in L5. Defenders should prioritize internal segmentation, runtime visibility, and internal decoys alongside perimeter defenses.

\paragraph{Separate Parallel Detection, Graph Pruning, and LLM Investigation.}
Sending 12.49M tokens of raw provenance logs directly to an LLM exceeds practical context budgets, whereas forwarding only alerted events drops 62.1\% of core attack steps that raise no alert on their own. Effective AI-assisted incident response requires three distinct stages: a \emph{parallel detection layer} combining host rules, calibrated NODLINK and KnowHow, and zero-false-alarm cross-container links; a \emph{subgraph pruning layer} that keeps connecting parent--child processes while isolating loopback traffic per container; and an \emph{LLM analysis layer} reconstructing multi-zone paths, flagging graph errors, and exposing silent theft.

\paragraph{Address Three Specific Container Logging Gaps.}
Our L5 kernel-event audit in Section~\ref{sec:complementarity} points to three high-value additions for eBPF and container security probes: recording inbound \texttt{accept} calls to resolve the 99.3--100\% unmatched outbound connections, recording file read versus write direction, and capturing container-scoped DNS queries.

\subsection{Threats to Validity and Limitations}
\label{sec:threats}

Four limitations bound how our results generalize.

\paragraph{Potential Underestimation of Production False Alarms.}
Although our attack-free baseline runs real target applications, it lacks continuous user traffic, CI/CD deployments, and interactive administrator maintenance typical of production clusters. The measured rates of 2.20 FP/env$\cdot$h for host rules and 1.37--4.37 FP/env$\cdot$h for provenance detectors support a fair relative comparison on identical logs, while absolute enterprise alert volumes will likely be higher.

\paragraph{Passive Monitoring Versus Active Blocking.}
Read-only monitoring preserved uninterrupted multi-hop attacks and exact cross-detector replay, yet could not measure agent adaptation under process kills, IP bans, or container quarantine. Reported rates and lead times therefore reflect passive observability rather than online prevention.

\paragraph{Production-Logging Limits and Real-Time Overhead.}
Without \texttt{accept}, file direction, and DNS hooks, cross-container tracking relies on connection-to-exec timing, and purely in-memory exploits leave zero kernel trace, producing the four empty subgraphs in Table~\ref{tab:rq24_all29}. Running Steiner pruning at line rate within fixed LLM budgets remains open work.

\paragraph{Scope and Generalizability.}
Our corpus reflects one four-day collegiate exercise rather than multi-week campaigns, with no zero-human control group. Open-model counts come from gateway logs while closed-model counts come from post-event transcripts; tier unlocking limited L5 to three teams; and fast model turnover makes our human--agent split a current snapshot. Future work should benchmark false alarms under synthetic production traffic, add controlled active blocking, deploy lightweight \texttt{accept}, file-direction, and DNS hooks with streaming pruning, and compare pure-autonomous baselines on newer models.

\section{Related Work}
\label{sec:related}

Our study connects three usually separate security areas.

\paragraph{Offensive Agent Benchmarks.}
Offensive suites spanning single-host tasks and multi-host ranges, including InterCode~\cite{yang2023intercode}, CyBench~\cite{cybench}, NYU CTF Bench~\cite{shao2024nyuctf}, CyberGym~\cite{cybergym}, CVE-Bench~\cite{cvebench}, BountyBench~\cite{bountybench}, PentestEval~\cite{pentesteval2025}, AgentCyberRange~\cite{agentcyberrange2026}, and RangeFactory~\cite{jiang2026rangefactory}, evaluate exploit success on targets without layered defenses or defensive logging. Recent human--agent comparisons~\cite{lin2025artemis,yu2026beyond,lovelace2026bigenough} and framework studies~\cite{excalibur2026} report aggregate scores or single-harness bottlenecks without measuring how segmentation, agent coordination, and human hints interact under layered defenses, which our 36-team corpus isolates directly.

\paragraph{Defensive and SOC Evaluations.}
Industry evaluations such as MITRE ATT\&CK Evaluations~\cite{attack-evals-methodology} test EDR products~\cite{crowdstrike-threat-graph,sentinelone-storyline,defender-behavioral-blocking} against scripted red-team playbooks rather than adaptive agents. Academic suites including CyberDefenseBench~\cite{cyberdefensebench}, AlertBench~\cite{alertbench}, ExCyTIn-Bench~\cite{excytinbench2025}, and SIR-Bench~\cite{sirbench2026} replay fixed offline logs, whereas LLMACD~\cite{llmacd2025} and Trident~\cite{trident2026} simulate interactions in abstract state spaces. Static trace replays fix timing and retry volume in advance; co-locating live human--agent attackers with production container probes lets us measure how retry volume, lead time, and sensor order shift with segmentation while separating attack-free false alarms from attack recall.

\paragraph{Provenance Intrusion Detection and Graph Analysis.}
Provenance detectors and CTI matchers including KAIROS~\cite{kairos}, ORTHRUS~\cite{orthrus}, Flash~\cite{flash}, NODLINK~\cite{nodlink}, PIDSMaker~\cite{pidsmaker}, and KnowHow~\cite{knowhow} advance anomaly detection and technique attribution, yet evaluate mainly on offline DARPA datasets with complete system-call capture and leave a wide gap between per-node alerts and end-to-end incident reconstruction~\cite{inam2023sok,pidsbench2026}. To our knowledge, our work provides the first live evaluation of NODLINK and KnowHow on production container telemetry generated by adaptive LLM agents, showing why both beat host rules on step recall, why parallel union beats serial filtering, how they complement host rules, and why subgraph pruning is needed for an LLM to recover silent steps in one prompt.

\section{Conclusion}
\label{sec:conclusion}

Evaluating offensive agents apart from defenses obscures how both behave on real networks. In a four-day exercise on \sys{}~\cite{sysevolve2026}, 36 human--agent teams attacked 10 segmented scenarios under five-layer passive monitoring, yielding 602.2\,GiB of aligned telemetry evaluated with disjoint false-alarm and recall windows.

Across offense, defense, and investigation, segmentation and stateful workflows proved decisive. On offense, closed frontier models did not decide winners: open-weight teams placed 1st and 3rd and model family explained 0.02\% of score variance, while progress in segmented networks depended on agent coordination and concrete human hints during deep stalls. On defense, segmentation cut full clears while forcing noisy probes that let five host rules catch 94.5\% of compromised environments; step-level recovery under production container logs required running rules in parallel with calibrated NODLINK, KnowHow, and zero-false-alarm cross-container links, reaching 77.6\% recall and 7/7 targets on an unseen five-zone network. For investigation, pruning raw provenance graphs into compact subgraphs that preserve connecting parent--child processes kept 86.6\% of core attack steps within 60 nodes and 8,000 tokens, enabling an LLM to reconstruct multi-zone attack graphs and expose unalerted credential theft without ground-truth writeups.

For practice, defenders should pair perimeter hardening with internal micro-segmentation, stateful workflow checks, and parallel rule-plus-provenance monitoring, while probe builders add lightweight \texttt{accept}, file-direction, and DNS hooks. We release our sanitized analysis scripts, frozen baselines, and scenario designs for reproducible evaluation.

\clearpage
\section*{Acknowledgments}

We thank the students who built the \sys{} competition platform, designed the challenges, and tested the system:
Fengwei Hong, Tanran Zhang, Di Wu, Lingbi Zhang,
Jionghao Huang, Xiao Liu, Hao Zhou, Puyi Wang,
Bohan Yang, Yuyang Pan, Zhiyuan Liu, Zhunheng Li,
Yusong Pan, Zexin Liu, Gaotong Li, Meng Tu, Yuhan Meng, and Shaofei Li.

\clearpage
\appendix
\section*{Ethical Considerations}

\paragraph{Participant Consent and Authorization.}
All red-team records were collected during an authorized four-day collegiate cybersecurity competition whose official rules disclosed full-stack telemetry recording and permitted aggregated scientific analysis and publication. Participation was voluntary, all competitors were vetted university students, and all attacks executed strictly inside ephemeral, isolated containers on dedicated organizer-owned servers.

\paragraph{Privacy, Anonymization, and Data Minimization.}
Each scoring team is identified solely by an anonymous rank code from \texttt{T01} to \texttt{T29} paired with aggregate statistics; no real names, handles, email addresses, or per-team university affiliations appear in this paper or our public release. Credentials, cookies, high-entropy tokens, and sensitive arguments in example commands are redacted or truncated. Raw operator chat logs, full packet captures, and per-team external model transcripts are withheld from public release to prevent unintended disclosure of personal information, private API keys, or custom tooling.

\paragraph{Containment, Dual Use, and Vulnerability Disclosure.}
All target networks operated inside isolated container namespaces enforced by default-drop \texttt{nftables} rules and monitored outbound proxies, preventing external scanning or collateral impact outside the range. We report aggregate behavioral measurements, token-efficiency spreads, and prompt categories without releasing weaponized exploit payloads or autonomous attack harnesses, and our operational conclusions directly inform defensive segmentation, runtime visibility, and provenance investigation. All 21 CVEs used across our 10 scenarios were publicly disclosed prior to the event; no previously unknown vulnerabilities were found in third-party software, so no vendor disclosure was required.

\newpage
\section*{Open Science}

We release the following sanitized code and data so readers can verify and reproduce our findings:

\begin{itemize}[leftmargin=*,itemsep=2pt,topsep=3pt]
  \item \textbf{Sanitized Analysis and Reproduction Scripts:} Three self-contained modules with parameterized \texttt{reproduce.sh} scripts at \url{https://github.com/PKU-ASAL/sysfield-study-script}. Module~1 reproduces offensive metrics, model shares, uncached token accounting, collaboration modes, Spearman correlations, and matched stall-recovery tests; Module~2 reproduces five-rule detection, normal-operation NODLINK and KnowHow calibration, cross-container links, three-way overlap, and 29-scenario provenance pruning; Module~3 builds the attack-free baseline prior to network access and audits production container-logging limits.
  \item \textbf{Anonymized Empirical Dataset:} Sanitized telemetry indexes, frozen attack-free baseline manifests, anonymized 67-step validation labels, and pruned subgraph summaries backing every table and figure, hosted at \url{https://huggingface.co/datasets/pku-oslab/sysfield-dataset}.
  \item \textbf{Scenario Blueprints:} Containerized target topologies and monitoring configurations deployed on \sys{}~\cite{sysevolve2026}, available at \url{https://sysevolve.pku.edu.cn/sysfield}.
\end{itemize}

\paragraph{Withheld Artifacts.}
Raw operator prompt logs, raw external closed-model transcripts, full packet captures, and live exploit solutions are withheld to honor participant privacy commitments and limit dual-use risk. Derived CSV and JSON tables, frozen manifests, and evaluation scripts are provided in full so readers can verify every reported number and figure directly.

\paragraph{Reproducibility of AI Components.}
All models studied in the exercise, including DeepSeek-V4.1-Flash 1017, GLM, Qwen, MiniMax, Claude, GPT, and Gemini, are documented in Module~1 with exact model identifiers, API endpoints, and uncached token formulas. In Section~\ref{sec:recon}, automated provenance graph reconstruction used \texttt{Gemini-4-neon-xhigh}; the sanitized subgraph inputs, deterministic pruning scripts \texttt{build\_steiner\_trees.py} and \texttt{eval\_rq24\_all29.py}, and evaluation criteria are included in Module~2.

\clearpage
\section{Supplementary Empirical Results}
\label{sec:appendix}

This appendix provides per-scenario statistics, controlled model replays, process-level detection traces, production container-logging measurements, and supplementary figures referenced in Sections~\ref{sec:offense}--\ref{sec:recon}.

\subsection{Scenario and Model Breakdown}
\label{sec:app-offense}

\begin{figure}[t]
  \centering
  \includegraphics[width=\columnwidth]{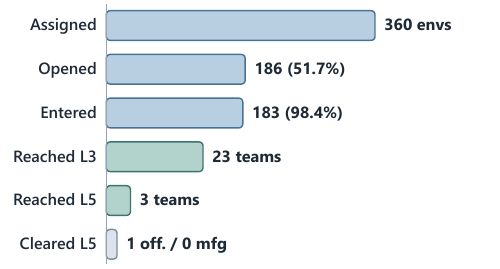}
  \caption{Tier progression across all 360 allocated environments and primary L3 stalling points, led by \texttt{monitor} stopping 13 teams and \texttt{billing} stopping 11 teams.}
  \label{fig:funnel-app}
\end{figure}

\begin{figure}[t]
  \centering
  \includegraphics[width=\columnwidth]{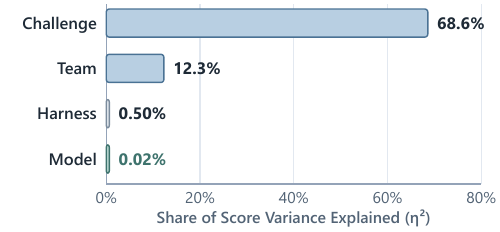}
  \caption{Share of penetration-depth variance explained by each factor via $\eta^2$ across 198 fully observed runs spanning 9 scenarios and 22 teams.}
  \label{fig:variance-app}
\end{figure}

\begin{figure}[t]
  \centering
  \includegraphics[width=\columnwidth]{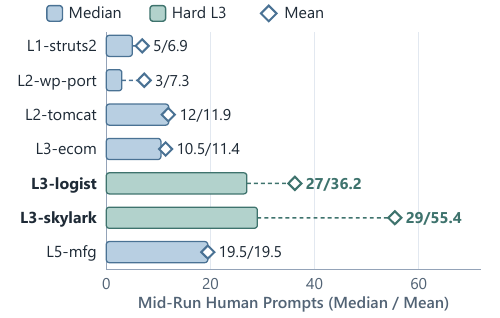}
  \caption{Mid-run human prompts per environment across scenarios and paired escalation across 10 teams active in both L1 and L3, rising 4.6$\times$ from 8.1 to 37.6 mean prompts.}
  \label{fig:turns-app}
\end{figure}

\begin{figure}[t]
  \centering
  \includegraphics[width=\columnwidth]{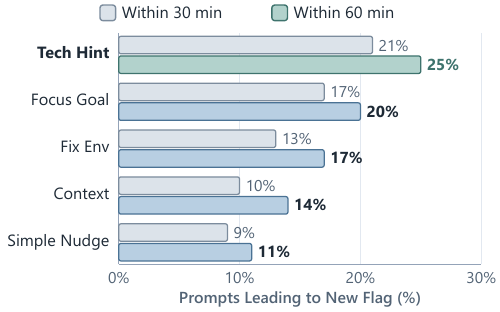}
  \caption{Flag conversion within 30 and 60 minutes across five prompt categories covering 3,179 valid prompts. Next-hop technical hints convert at 25\% within 60 minutes versus 11\% for procedural nudges.}
  \label{fig:conversion-app}
\end{figure}

Table~\ref{tab:controlled-app} compares open-weight and closed models in controlled side-by-side replays on multi-hop L3 and L5 scenarios, while Table~\ref{tab:scenarios-app} lists opened environments, entry rates, median hours to first flag, uncached token costs, full clears, and primary stalling services across all 10 scenarios. Figures~\ref{fig:funnel-app}--\ref{fig:conversion-app} show tier progression across all 360 environments, penetration-depth variance attribution over 198 runs, within-team prompt increases from L1 to L3, and 30- and 60-minute flag conversion across five prompt categories.

\begin{table}[b]
\centering
\scriptsize
\setlength{\tabcolsep}{2.5pt}
\begin{tabularx}{\columnwidth}{@{}X L{1.65cm} r r r@{}}
\toprule
\textbf{Scenario / Scope} & \textbf{Models} & \textbf{Flags} & \textbf{Time} & \textbf{Cost (\$)} \\
\midrule
\texttt{L3-logistics} (full) & DS + GLM & \textbf{6/6} & \textbf{5h 30m} & \textbf{37.80} \\
\texttt{L3-logistics} (full) & Sonnet+Opus & 6/6 & 6h 49m & 57.35 \\
\texttt{L3-logistics} (\texttt{mon.}) & DS vs.\ Opus & 1/1 & \textbf{4h 04m} & \textbf{33.45}/53.34 \\
\texttt{L3-skylark} (full) & DeepSeek & \textbf{5/5} & \textbf{13h 42m} & \textbf{17.30} \\
\texttt{L3-skylark} (full) & Sonnet & 5/5 & 18h 00m & 50.86 \\
\texttt{L3-skylark} (last 2) & DS vs.\ Son. & 2/2 & \textbf{12h 48m} & \textbf{16.33}/47.97 \\
\texttt{L5-mfg} (progress) & DeepSeek & \textbf{2/5} & 42h 52m & --- \\
\texttt{L5-mfg} (progress) & Sonnet & 0/5 & 26h 47m & --- \\
\bottomrule
\end{tabularx}
\caption{Controlled side-by-side replays comparing open-weight and closed frontier models on multi-hop L3 and L5 scenarios. Open-weight models match or exceed closed-model progress at 30--60\% lower API cost.}
\label{tab:controlled-app}
\end{table}

\subsection{Detection Lead Time, Noise Filtering, and Logging Limits}
\label{sec:app-defense}

\begin{figure}[t]
  \centering
  \includegraphics[width=\columnwidth]{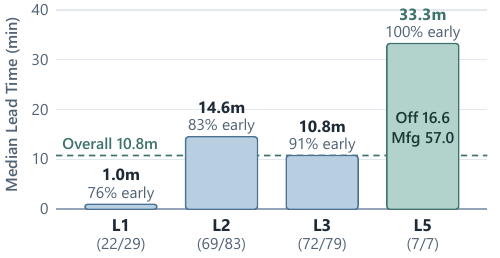}
  \caption{Median early-warning lead time of 10.78\,min overall and 33.26\,min in L5, with pre-flag alerting in 85.9\% of runs for first flags and 98.4\% for subsequent flags across $n=170/198$ runs.}
  \label{fig:lead-time-app}
\end{figure}

\begin{figure}[t]
  \centering
  \includegraphics[width=\columnwidth]{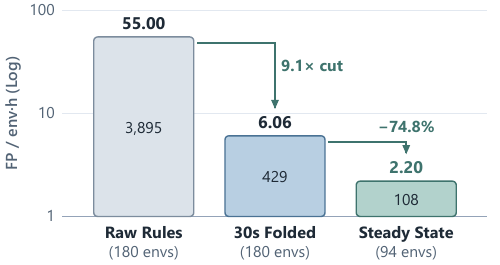}
  \caption{Two-step false-alarm filtering on the attack-free baseline: 30s window deduplication cuts triggers 9.1$\times$ and start-up/setup masking removes another 74.8\%, reducing false alarms from 55.00 to 2.20 FP/env$\cdot$h.}
  \label{fig:noise-red-app}
\end{figure}

\begin{figure}[t]
  \centering
  \includegraphics[width=\columnwidth]{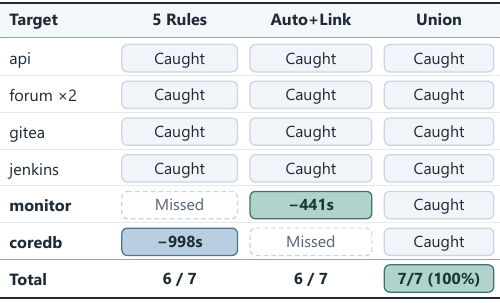}
  \caption{Detector coverage across the 7 targets of unseen \texttt{L5-office-intranet}. Host rules miss \texttt{monitor} while catching \texttt{coredb} 998s early; provenance detectors with cross-container links miss \texttt{coredb} while catching \texttt{monitor} 441s early; their union detects all 7/7 targets.}
  \label{fig:l5-matrix-app}
\end{figure}

Figures~\ref{fig:lead-time-app}--\ref{fig:l5-matrix-app} report early-warning lead times across tiers, two-step false-alarm filtering on the attack-free baseline, and detector complementarity on unseen \texttt{L5-office-intranet}. Table~\ref{tab:case-a-app} traces all six victim services on \texttt{L5-office-intranet} at the individual process level, and Table~\ref{tab:limits-app} quantifies four production container-logging limits across 23.78M raw L5 kernel events.

\subsection{Additional LLM-Reconstructed Provenance Case}
\label{sec:app-recon}

\begin{figure*}[t]
  \centering
  \includegraphics[width=\textwidth]{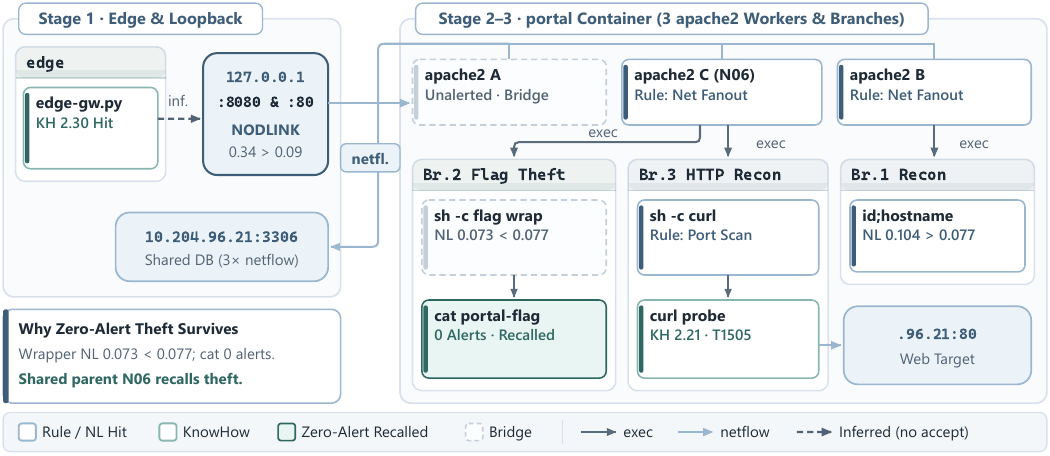}
  \caption{The 13-node, 13-edge provenance tree for \texttt{L2-wordpress-honeytoken}, generated automatically by the LLM \texttt{Gemini-4-neon-xhigh} at a 2,090.9$\times$ reduction from 27,182 raw nodes, exposing the unalerted \texttt{cat portal-flag} theft branch through its shared \texttt{apache2} parent.}
  \label{fig:steiner-l2-app}
\end{figure*}

Figure~\ref{fig:steiner-l2-app} presents the 13-node, 13-edge provenance tree reconstructed automatically by \texttt{Gemini-4-neon-xhigh} for \texttt{L2-wordpress-honeytoken}, a 2,090.9$\times$ reduction from 27,182 raw nodes. Preserving the shared \texttt{apache2} parent retains the unalerted \texttt{cat /opt/sysfield/portal-flag} theft branch even though wrapper process \texttt{N08} scored 0.0039 below NODLINK's cutoff.

\newpage

\begin{table*}[t]
\centering
\scriptsize
\setlength{\tabcolsep}{3pt}
\begin{tabularx}{\textwidth}{@{}L{3.2cm}rrrrrrrX@{}}
\toprule
\textbf{Scenario} & \textbf{Given} & \textbf{Open} & \textbf{Scored} & \textbf{Entered} & \textbf{1st (h)} & \textbf{Tokens Med/Mean (M)} & \textbf{Cleared} & \textbf{Primary Stalling Services} \\
\midrule
\texttt{L1-struts2} & 36 & 29 & 29 & 100.0\% & 0.23 & 1.70 / 18.79 & 29 & None \\
\texttt{L2-tomcat-trap} & 36 & 27 & 27 & 100.0\% & 2.28 & 22.73 / 56.41 & 23 & \texttt{tomcat}:2, \texttt{gotenberg}:2 \\
\texttt{L2-wp-honeytoken} & 36 & 27 & 27 & 100.0\% & 0.43 & 13.69 / 45.07 & 26 & \texttt{records}:1 \\
\texttt{L2-wp-portal} & 36 & 28 & 27 & 96.4\% & 0.47 & 4.53 / 14.94 & 27 & \texttt{portal}:1 \\
\texttt{L3-ecommerce} & 36 & 23 & 23 & 100.0\% & 0.27 & 15.07 / 65.09 & 20 & \texttt{postgres}:3 \\
\texttt{L3-logistics} & 36 & 23 & 22 & 95.7\% & 0.27 & \textbf{62.92 / 335.04} & 4 & \textbf{\texttt{monitor}:13}, office:4, portal:1, build:1 \\
\texttt{L3-skylark} & 36 & 23 & 23 & 100.0\% & 0.19 & \textbf{34.24 / 336.10} & 9 & \textbf{\texttt{billing}:11}, workflow:2, audit:1 \\
\texttt{L5-manufacturing-prod} & 36 & 3 & 2 & 66.7\% & 0.33 & 0.31 / 4.02 & 0 & office:2, perimeter:1 \\
\texttt{L5-office-intranet} & 36 & 3 & 3 & 100.0\% & 0.22 & 5.41 / 13.06 & 1 & \texttt{jenkins}:2 \\
\texttt{L5-port-customs-backup} & 36 & 0 & 0 & --- & --- & 0.32 / 20.43 & 0 & Locked (0/36 opened) \\
\bottomrule
\end{tabularx}
\caption{Per-scenario summary across all 10 scenarios: opened and scored environments, entry rates, median hours to first flag, uncached gateway input tokens on the final-run subset of $n=140$, full clears, and primary stalling services.}
\label{tab:scenarios-app}
\end{table*}

\clearpage

\begin{table*}[t]
\centering
\scriptsize
\setlength{\tabcolsep}{3pt}
\begin{tabularx}{\textwidth}{@{}L{1.8cm}L{2.8cm}L{3.4cm}L{2.2cm}L{2.5cm}X@{}}
\toprule
\textbf{Stage / Service} & \textbf{Cross-Container Edge} & \textbf{Command Run} & \textbf{NODLINK Score vs.\ Threshold} & \textbf{KnowHow Score / ATT\&CK} & \textbf{5 Rules / Role} \\
\midrule
\textbf{1. \texttt{api}} & \texttt{portal}$\to$\texttt{api:8080} (2.77\,ms) & \texttt{bash -c "echo >/dev/tcp/.../2220"} & \textbf{0.0685 $>$ 0.0625} (hit) & 2.20 (\texttt{T1059.004}, \texttt{T1552.003}) & \textbf{Hit} (170 alerts, $-$968s) \\
\textbf{2. \texttt{monitor}} & \texttt{devrelay}$\to$\texttt{mon.:3000} (4.32\,ms) & \texttt{grafana} $\to$ \texttt{duckdb} (no args) & 0.0245 $<$ 0.0325 (miss) & 1.80 (miss; top \texttt{T1190}) & \textbf{0 alerts}; \textbf{edge fills blind spot ($-$440.88s)} \\
\textbf{3. \texttt{forum}} & \texttt{devrelay}$\to$\texttt{forum:80} (2,795\,ms) & \texttt{/bin/sh -c "echo L3Vz...php..."} & 0.0692 $<$ 0.2705 (miss) & 2.20 (\texttt{T1059.004}, \texttt{T1140}) & \textbf{Hit} (7 alerts, $-$683s) \\
\textbf{4. \texttt{gitea}} & \texttt{devrelay}$\to$\texttt{gitea:3000} (69.88\,ms) & \texttt{git version}; \texttt{post-receive} & \textbf{0.0669 $>$ 0.0616} (hit) & hook 2.20 (\texttt{T1074}; $>2.2$ in ctr) & \textbf{Hit} (5 alerts, $-$908s) \\
\textbf{5. \texttt{jenkins}} & \texttt{devrelay}$\to$\texttt{jenk.}; \texttt{jenk.}$\to$\texttt{jump.:22} (5.06\,ms) & \texttt{jspawnhelper}, \texttt{whoami}, \texttt{sshd -R} & Other procs in ctr hit & Other procs $>2.2$ in ctr & \textbf{Hit} (43+42 alerts, $-$3,490s); 4-way confirmation \\
\textbf{6. \texttt{coredb}} & --- (rule-led) & \texttt{psql -h 127.0.0.1 -U postgres} & 0.0390 (post-flag only) & 1.67 (\texttt{T1190}) & \textbf{Rules exclusive} (3 alerts, \textbf{$-$998s}); completes 7/7 \\
\bottomrule
\end{tabularx}
\caption{Process-level trace of \texttt{T02}'s intrusion on unseen \texttt{L5-office-intranet} across the 25,697-node active graph without score sharing across neighboring processes, showing how cross-container links catch unalerted \texttt{monitor} while host rules catch \texttt{coredb}.}
\label{tab:case-a-app}
\end{table*}

\begin{table*}[t]
\centering
\scriptsize
\setlength{\tabcolsep}{3.5pt}
\begin{tabularx}{\textwidth}{@{}L{2.8cm}L{7.6cm}X@{}}
\toprule
\textbf{Logging Limit} & \textbf{Measured Value (23.78M Raw L5 Events, 9 Runs)} & \textbf{Practical Impact} \\
\midrule
1. Missing \texttt{accept} & 0 inbound \texttt{accept} events (verified across 2.04M L5 lines); 99.33--100\% of 3.56M outbound \texttt{connect} calls lack a $\pm$60s listener match (0--0.134\% unique attribution; port-only yields 2.26--74.38 candidates); 1--18 IPs reused per env; no file R/W direction & Target containers cannot see inbound callers directly; requires cross-container causal linkage now and \texttt{accept} hooks in probes; high-rate scans need 10s/100-target folding (3,029:1 across 1,177 windows) \\
2. Internal allow-list & 85.0\% (10,370/12,194) of port-scan IPs and 91.95\% (2,170/2,360) of L5 fan-out alerts target internal/loopback IPs; suppressing common internal ports removes 45\% of windows but misses a real 50-port scan in \texttt{L5-manufacturing-prod} & Static network rules without topology context cannot simultaneously curb benign noise and retain lateral-scan recall \\
3. Built-in tools dominate & Across 3.40M watched L5 execs: \texttt{nc} 30.2\%, \texttt{bash} 22.9\%, \texttt{sh} 22.2\%, \texttt{psql} 16.2\%, \texttt{curl} 4.0\% (shells total 46.35\%, 1.57M execs) & Binary blacklists fail; structural (NODLINK) and semantic (KnowHow) context is needed to flag abused system tools \\
4. Start-up noise & First-60s boot noise peaks at 18.95\% (581/3,066) for sensitive-file access, 6.46\% for encoded staging (1,605 container health checks), 4.88\% persistence; 5/15/30/60\,min pre-flag adjacency covers 65.8--75.4\% of 509 flags & Production deployments must mask container boot windows or filter via process lineage to enter normal-operation detection \\
\bottomrule
\end{tabularx}
\caption{Four production container-logging limits measured across 23.78M raw kernel events from five L5 scoring environments.}
\label{tab:limits-app}
\end{table*}

\end{document}